%% file: main.tex
\documentclass[letterpaper,twocolumn,10pt]{article}
\usepackage{usenix-2020-09}
\hypersetup{pdfstartview={XYZ null null 1.5}}

\usepackage{booktabs}
\usepackage{amsmath}
\usepackage{amssymb}
\usepackage{xspace}
\usepackage{balance}
\usepackage{comment}
\usepackage{paralist}
\usepackage{extdash}
\usepackage{ifthen}  %
\usepackage{graphicx}
\usepackage{cprotect}
\usepackage[font=small,labelfont=bf]{caption}
\usepackage{subcaption}
\usepackage[linesnumbered,ruled,vlined]{algorithm2e}
\usepackage{xurl}
\usepackage[moderate,leading=normal,margins=normal,sections=tight,lists=tight,bibnotes=normal]{savetrees}
\usepackage[compact]{titlesec}
\usepackage{caption}
\newcommand{\stitle}[1]{\vspace{0.2em}\noindent\textbf{#1.}}
\newcommand{\sref}[1]{\S\ref{#1}}

\newcommand{\arxivauthors}{%
  {\normalfont\large
   Yibo Huang\textsuperscript{1}\enspace
   Qirong Xia\textsuperscript{2}\enspace
   Nam Sung Kim\textsuperscript{2}\enspace
   Vijay Chidambaram\textsuperscript{1}\enspace
   Dixin Tang\textsuperscript{1}\enspace
   Emmett Witchel\textsuperscript{1}}\\[2pt]
  {\normalsize
   \textsuperscript{1}The University of Texas at Austin\qquad
   \textsuperscript{2}University of Illinois Urbana-Champaign}%
}

\newcommand{\sys}{Dusa\xspace}
\newcommand{\softcontrol}{Fidi\xspace}

\usepackage[utf8]{inputenc}
\usepackage{booktabs} %
\usepackage{pifont}   %
\usepackage{xcolor}   %
\usepackage{multirow}
\usepackage{tikz}
\usetikzlibrary{arrows.meta, positioning, decorations.pathreplacing}

\AtBeginDocument{%
  }

\begin{document}

\title{\sys: A Residency-Driven File System for CXL-SSDs}

\author{\arxivauthors}

\pagestyle{plain}

\maketitle

\begin{abstract}
CXL-based solid-state drives (CXL-SSDs) promise memory-speed
persistence at SSD capacity by exposing NAND flash through a
persistent DRAM cache.
Realizing this promise requires avoiding expensive cache misses
and moving data between DRAM and NAND in bulk. Simply adding
prefetching to existing file systems is insufficient, even when
it achieves near-perfect cache hit rates.

We present \sys, a file system for unmodified CXL-SSDs built
around a key insight: \emph{residency}, rather than sequentiality,
should drive write placement.
\sys uses resident segments as a persistent write buffer,
replenishing their free space by swapping segments between DRAM
and NAND in bulk without relocating live file data.
\sys organizes metadata updates to avoid cache misses and
packs them into shared pages to reduce write amplification.
We also develop
\softcontrol, a software-based residency manager that tracks
cache contents and controls which pages are evicted without
modifying device firmware.

On Samsung's CMM-H, \sys achieves a geometric-mean speedup
of 2.6$\times$ over the fastest of four existing file systems
on Filebench workloads, and outperforms F2FS
enhanced with prefetching by 1.2--3.8$\times$.
\sys reduces synchronous append latency by
66--95\% and sustains write throughput near the device's bulk
page-replacement bandwidth. Even without \softcontrol or vendor
cache-control commands, \sys outperforms the fastest baseline
by 2.1$\times$ (geometric mean).
\end{abstract}

\input{introduction}
\input{background}
\input{overview}
\input{dusa}
\input{fidi}
\input{evaluation}
\input{related}
\input{conclusion}

\balance
\newpage
\bibliographystyle{plain}
\bibliography{cxl-fs}

\end{document}

%% file: introduction.tex
\section{Introduction}

CXL-based solid-state drives (CXL-SSDs)~\cite{hello-bytes,cxl-flash,
cmm-h-hotstorage25,cmm-h-vector-search,cmm-h-arxiv,cmm-h-pmem,itme}
offer the promise of memory-speed persistence at SSD capacity.
For example, Samsung's CXL Memory Module-Hybrid (CMM-H) exposes
1~TB of NAND flash through a 48~GB DRAM cache, allowing software to
access storage using CPU loads and stores over \texttt{CXL.mem}.
Power-loss protection makes the device DRAM
persistent~\cite{cmm-h-arxiv,cmm-h-pmem,cxl-pm-gpf}: a write that
reaches device DRAM need not wait for NAND to become durable.
The device can subsequently transfer dirty pages to NAND in bulk.
Thus, CXL-SSDs offer an attractive combination: near-DRAM latency
for individual persistent writes and NAND bandwidth for sustained
writes. Many applications need both: mail servers persist messages
before acknowledging receipt~\cite{rfc5321}, and databases persist
their logs on transaction commits~\cite{postgres-wal}, while both
must sustain high write rates under load.

\begin{figure}[t]
    \centering
    \begin{subfigure}[t]{0.48\columnwidth}
        \centering
        \includegraphics[width=\columnwidth]{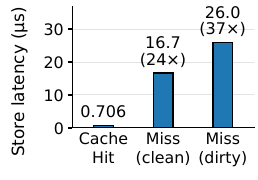}
        \caption{Latency of a store to a resident page versus a miss.}
        \label{fig:residency-motivation-latency}
    \end{subfigure}
    \hfill
    \begin{subfigure}[t]{0.48\columnwidth}
        \centering
        \includegraphics[width=\columnwidth]{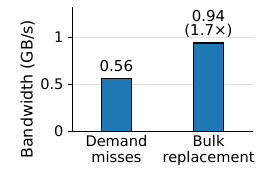}
        \caption{Bandwidth of page replacement one miss at a time versus in bulk.}
        \label{fig:residency-motivation-bandwidth}
    \end{subfigure}

    \caption{\textbf{Why file systems for CXL-SSDs must care about residency.}
    \textbf{(a)} On CMM-H, a store to a non-resident page is
    24--37$\times$ slower than a store to a resident page,
    depending on whether the evicted page is clean or dirty.
    \textbf{(b)} Once the cache is full, replacing pages one miss
    at a time achieves only 0.56\,GB/s, whereas bulk replacement
    with eviction and prefetch commands achieves 0.94\,GB/s.
    Thus, achieving low write latency requires writes to hit in
    the cache, while achieving high sustained write throughput
    requires bringing writable space into the cache in bulk.}
    \label{fig:intro}
\end{figure}

However, achieving good performance on CXL-SSDs hinges on whether
writes hit in the device DRAM cache. We call a page whose contents
are in device DRAM \emph{resident}. On CMM-H, even a full-page
overwrite to a non-resident page must wait for a NAND read and
potentially a dirty page writeback.
As Figure~\ref{fig:intro} shows, a store that misses in the
device cache is 24--37$\times$ slower than one that hits.
Furthermore, demand misses move pages individually between DRAM
and NAND, limiting write throughput to 60\% of the bandwidth
of bulk replacement (\sref{sec:background}).
Thus, achieving both low write latency and high sustained write
throughput requires directing writes to resident pages and
replenishing resident free space in bulk, ahead of writes.

Thus, \emph{residency} must be a first-class concern for file systems
on CXL-SSDs.
Existing block and persistent memory file systems~\cite{ext4,f2fs,nova,wofs}
choose write locations without regard to device-cache residency.
Is prefetching these locations sufficient?
We modified F2FS~\cite{f2fs} to prefetch each log's next segment and
disabled in-place updates.
Despite achieving a device-cache hit rate of at least 99.2\% on Filebench,
modified F2FS
achieves only 19\% of the device bulk write bandwidth on Fileserver (\sref{sec:f2fs-plus}).
Bottlenecks such as writer serialization and synchronous
metadata checkpoints remain.
Achieving high cache hit rates is thus necessary but insufficient:
the file system must also exploit the low latency and memory
interface of resident pages.
Log-structured file systems~\cite{lfs,f2fs} organize writes around
\emph{sequentiality}, aggregating small updates into large sequential
writes and relocating live data during segment cleaning to maintain
contiguous free space.
On CXL-SSDs, however, \emph{residency, rather than sequentiality,
should drive write placement}.
The device DRAM cache enables a file system to decouple write
placement from bulk data movement: foreground writes can target
fragmented resident free space, while background transfers between
DRAM and NAND utilize device bandwidth.
Thus, a file system can achieve both low write latency and high
write bandwidth without relocating live file data to consolidate
free space.
Unlike ByteFS and SkyByte~\cite{bytefs,skybyte}, which introduce
specialized device write buffers, we seek to exploit CXL-SSDs
without modifying their firmware.

We design and implement \sys, a residency-aware file system for
unmodified CXL-SSDs (\sref{sec:design}).
\sys uses most of the device DRAM cache as a persistent write
buffer, allocating free space within resident segments for
out-of-place file data writes and metadata log appends.
Each update is persisted at its assigned device address,
without requiring further relocation by the file system.
\sys replenishes resident free space by \emph{swapping segments}:
it evicts a resident segment (a contiguous 2~MB range on CMM-H) and
prefetches a non-resident segment with more free space.
Unlike log cleaning, swapping does not relocate live data or
change file mappings; neither segment needs to be empty.
\sys favors swaps that yield the most additional resident free space
and runs many swaps concurrently in the background to utilize device
bandwidth. Space freed by overwrites and deletions can be reused
immediately if it is resident, so short-lived data need not reach
NAND.
By separating foreground allocation from bulk data movement,
\sys allows concurrent writes to resident segments while moving
data between DRAM and NAND in the background.

\sys also organizes its data structures around residency: a persistent
update should either write to resident free space or modify metadata
that \sys intends to keep resident. File writes first update the
volatile host page cache and are written out of place into the
persistent write buffer on writeback or \texttt{fsync}. \sys records
metadata updates in fine-grained per-inode logs~\cite{nova}, allowing
updates to different files to proceed independently. It packs log
entries from different inodes into shared pages to reduce write
amplification from page-granular NAND writeback, and links log entries
\emph{backward} so an append does not modify an earlier, potentially
non-resident log page. \sys reserves part of the device cache for
critical metadata updated in place, such as inode tables and
journals, and another part for transient reads. Host DRAM caches file
data and metadata, leaving most device DRAM available for persistent
writes.

The effectiveness of this design depends on keeping the intended
pages resident.
The Samsung CMM-H device cache is set-associative: evicting a page frees a slot
only in its own cache set. Prefetching a page into a different,
full cache set can therefore displace a page that \sys still needs,
even when preceded by an explicit eviction.
The device
reports neither its cache contents nor, on CMM-H, its address-to-set
mapping. We develop \softcontrol to enable software to track and
control cache residency without modifying device firmware
(\sref{sec:fidi}). Its key idea is that accesses to resident pages
leave the contents of a demand-filled cache unchanged.
By explicitly managing admissions and evictions, and requiring
its clients to access only admitted pages, \softcontrol can
track cache contents without directly observing the hardware cache.
With knowledge of the cache organization,
\softcontrol selects eviction victims using an eviction command or
by steering a deterministic replacement policy such as
LRU~\cite{reload-refresh}. We determine CMM-H's address-to-set mapping
using timing measurements (\sref{sec:implementation}). \softcontrol
improves the predictability of \sys's write placement and isolates
its cache regions
under its device assumptions;
unexpected evictions affect performance, not
file-system correctness.

We implemented \sys in Linux and evaluated it on Samsung's CMM-H and
emulated CXL-SSDs (\sref{sec:evaluation}). On CMM-H, a Varmail append
followed by \texttt{fsync} averages 95\,$\mu$s on \sys, compared with
278--1,857\,$\mu$s on Ext4, F2FS, NOVA, and
WOFS~\cite{ext4,f2fs,nova,wofs}. Across five Filebench workloads,
\sys achieves a geometric-mean speedup of 2.6$\times$ over the fastest
of these four baselines on each workload, and outperforms F2FS with
prefetching by 1.2--3.8$\times$. Even without \softcontrol and the
vendor's cache-control commands, \sys outperforms the fastest of the
four original baselines on every workload, by 2.1$\times$ in the
geometric mean. \softcontrol further improves geometric-mean throughput
by 24--27\% over variants without residency control.
On a synchronous append workload, \sys sustains
0.92--0.94~GB/s with cache budgets as small as 64~MB,
matching CMM-H's measured bulk page-replacement bandwidth.
On emulated CXL-SSDs,
\sys achieves 2.4$\times$ the geometric-mean Filebench throughput of
ByteFS~\cite{bytefs}, a file system that requires custom device firmware.

\stitle{Contributions}
This paper makes three contributions.
\begin{compactitem}

\item We design \sys, a residency-aware file system for CXL-SSDs
that decouples write placement from bulk data movement.
\sys allocates resident free space, replenishes it through segment
swapping without relocating live file data, and organizes metadata
updates to avoid cache misses and reduce write
amplification (\sref{sec:design}).

\item We design \softcontrol, a mechanism for tracking and
controlling residency in a hardware-managed device cache without
firmware modifications. It enables set-aware replacement using
device commands or a deterministic replacement policy (\sref{sec:fidi}).

\item We evaluate \sys on real and emulated CXL-SSDs, demonstrating
low-latency persistent writes, sustained synchronous write throughput
near the measured bulk page-replacement bandwidth, and higher
application throughput than existing file systems, even without
explicit residency control (\sref{sec:evaluation}).
\end{compactitem}

%% file: background.tex
\section{Background and Motivation}
\label{sec:background}

We describe the architecture of CXL-SSDs using Samsung's CMM-H
as a running example, and identify the hardware characteristics
that motivate residency-driven file-system design.

\subsection{CXL-Based Solid-State Drives}
\label{sec:cxl-ssd}

Compute Express Link (CXL) is an interconnect technology built on
the PCIe physical layer~\cite{cxl-spec}. It defines three protocols:
\texttt{CXL.io} for protocol negotiation and host-device initialization,
\texttt{CXL.cache} for coherent device access to host memory,
and \texttt{CXL.mem} for cacheline-granular host access to device-attached
memory using CPU loads and stores.

\begin{figure}[!t]
\centering
\includegraphics[width=0.95\columnwidth]{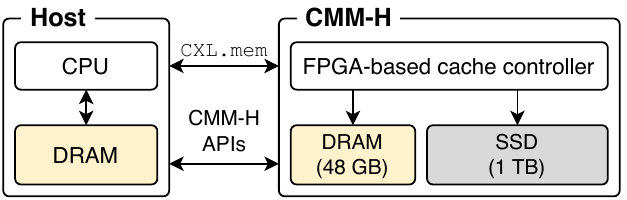}
\caption{CMM-H architecture.}
\label{fig:cmmh-arch}
\end{figure}

A CXL-SSD is a CXL Type-3 device that supports \texttt{CXL.io} and
\texttt{CXL.mem}. It combines a small, fast DRAM tier with a slow NAND
tier of terabyte-scale capacity. Generic CXL-SSDs use the device DRAM
as a firmware-managed page cache for NAND and expose the NAND capacity
to the host as memory~\cite{cylon}. When an access reaches the device,
the controller checks whether the containing page is cached. A hit is
served from DRAM; a miss requires a NAND fetch. To make room, the
controller may evict a resident page and write it back if it is dirty.
Samsung CMM-H and the CXL-hybrid device underlying SK hynix's ITME
follow this model~\cite{cmm-h-arxiv,cmm-h-vector-search,itme}.
Other CXL-SSD designs use customized DRAM organizations~\cite{skybyte,bytefs,lm-cxd}.
This work focuses on generic, unmodified CXL-SSDs and uses CMM-H
(Figure~\ref{fig:cmmh-arch}) as a running example.

On CMM-H, the device's DRAM cache is in the persistence domain.
Upon power loss, a Global Persistent Flush (GPF) writes dirty
pages from device DRAM to
NAND~\cite{cmm-h-pmem,cxl-pm-gpf,transparent-dax},
with chassis or rack backup power sustaining the device until
the flush completes~\cite{cmm-h-pmem}.
Thus, stores are durable once they reach device DRAM;
software need not wait for NAND writeback.

\stitle{CMM-H case study}
\label{sec:cache-organization}
CMM-H's DRAM cache is an 8-way set-associative cache with
4\,KB pages and LRU replacement~\cite{cmm-h-arxiv,cmm-h-hotstorage25}.
Its capacity is 48\,GB. Our measurements (\sref{sec:implementation})
show that it is divided into two classes of sets: class A has
32\,GB in 1M sets, and class B has 16\,GB in 512K sets. Address bit~15
selects the class, so runs of eight consecutive pages alternate between
the two classes.

CMM-H provides cache-control commands that let software manage the
DRAM cache directly.
\texttt{mm\_prefetch} and \texttt{mm\_evict} asynchronously bring
page-aligned ranges into DRAM and remove them; eviction writes dirty
pages back. \texttt{mm\_flush} writes dirty pages back without evicting
them, and \texttt{mm\_checkprogress} reports a command's progress.
These commands do not bypass the hardware cache organization:
a prefetch into a full set still triggers hardware-managed
replacement. Without \texttt{mm\_prefetch}, software must access
a non-resident page to bring it into DRAM, stalling the accessing
thread. Without \texttt{mm\_evict}, software must rely on the
device's replacement policy to displace pages.

\subsection{CXL-SSD Challenges}
\label{sec:challenges}
We characterize CMM-H on a host with an Intel Xeon 6787P CPU
(86 cores with SMT disabled) and 503\,GB of DRAM, running
Linux 6.18. We measure load and store bandwidth using 40 threads,
each pinned to its own core, over address ranges that fit within
(23\,GB) or exceed (128\,GB) the device cache.
Table~\ref{tab:cmmh-performance} summarizes the results.

\begin{table}[t]
\centering
\caption{CMM-H performance characteristics.}
\label{tab:cmmh-performance}
\footnotesize
\setlength{\tabcolsep}{4pt}
\begin{tabular*}{\columnwidth}{@{\extracolsep{\fill}}lr@{}}
\toprule
\textbf{Measurement} & \textbf{CMM-H} \\
\midrule
Load / store to a resident page (idle) & 597 / 706\,ns \\
Load from a non-resident page (median) & \\
\quad free way / clean victim / dirty victim & 16.7 / 16.7 / 26.0\,$\mu$s \\
Sequential read / write, 23\,GB range & 24.0 / 13.7\,GB/s \\
Random read / write, 23\,GB range & 20.8 / 16.6\,GB/s \\
Sequential read / write, 128\,GB range & 0.60 / 0.56\,GB/s \\
Random read / write, 128\,GB range & 0.61 / 0.56\,GB/s \\
Prefetch command / eviction of dirty pages & 2.79 / 1.41\,GB/s \\
Eviction followed by prefetch & 0.94\,GB/s \\
\bottomrule
\end{tabular*}
\end{table}

\stitle{Cache misses are expensive}
Loads and stores to resident pages take 597\,ns and 706\,ns,
respectively. An access to a non-resident page, however, must
wait for a NAND fetch. For both loads and stores, the median
miss latency is 16.7\,$\mu$s when the target set has a free slot
or a clean victim, and 26.0\,$\mu$s when a dirty victim must
first be written back. Thus, even a store that overwrites an
entire page incurs NAND latency on a cache miss.

\stitle{Demand-driven replacement limits bandwidth}
Demand misses move pages individually between DRAM and NAND,
stalling the threads that trigger them. When accessing a range
larger than the cache, 40 threads achieve sequential read and
write bandwidths of only 0.60 and 0.56\,GB/s, compared with
24.0 and 13.7\,GB/s when the range fits in the cache.
Explicit eviction followed by prefetching replaces pages
in bulk at 0.94\,GB/s using a single thread.
Bulk replacement thus achieves higher bandwidth while allowing
other threads to continue accessing resident pages.

\stitle{Small updates incur page-granular writeback}
Although CXL-SSDs support cacheline-granular accesses, CMM-H
writes dirty pages back to NAND at 4\,KB granularity.
Scattered, small metadata updates can therefore incur substantial
write amplification. Aggregating updates within resident pages
before eviction reduces the amount of data written to NAND.

\colorlet{wbzero}{orange!30}
\colorlet{wbone}{blue!42}
\colorlet{wbzerotext}{orange!40!black}
\colorlet{wbonetext}{blue!75!black}
\tikzset{
  wbcell/.style={draw, minimum width=0.8cm, minimum height=0.42cm,
    inner sep=0pt, outer sep=0pt},
  wbslot/.style={draw, minimum width=1.2cm, minimum height=0.42cm,
    inner sep=0pt, outer sep=0pt},
  wbflow/.style={-{Stealth[length=1.6mm]}, semithick},
}
\newcommand{\wbfigure}{%
\begin{tikzpicture}[x=1cm, y=1cm, font=\scriptsize]
  \foreach \d/\c in {0/wbzero, 1/wbone, 2/wbzero, 3/wbone, 4/wbzero,
      5/wbone, 6/wbzero, 7/wbone}
    \node[wbcell, fill=\c] (n\d) at (1.8+0.8*\d, 0) {\d};
  \node[anchor=east, align=right, inner sep=0pt] at (1.25, 0)
    {storage\\pages};
  \foreach \d in {2, 7}
    \node[inner sep=0pt, font=\tiny\itshape] at (1.8+0.8*\d, -0.33) {free};

  \node[inner sep=0pt, font=\scriptsize\bfseries] at (1.9, 2.74)
    {Conventional write buffer};
  \node[inner sep=0pt] at (1.9, 2.34) {any page in any slot};
  \foreach \d/\x/\y/\c in {1/1.3/1.92/wbone, 4/2.5/1.92/wbzero,
      3/1.3/1.50/wbone, 5/2.5/1.50/wbone}
    \node[wbslot, fill=\c] at (\x, \y) {\d};

  \node[inner sep=0pt, font=\scriptsize\bfseries] at (6.15, 2.74)
    {CXL-SSD DRAM cache};
  \foreach \s/\x/\t/\b/\c/\tc in {0/5.3/0/4/wbzero/wbzerotext,
      1/7.0/3/5/wbone/wbonetext} {
    \node[wbslot, fill=\c] (t\s) at (\x, 1.92) {\t};
    \node[wbslot, fill=\c] (b\s) at (\x, 1.50) {\b};
    \node[inner sep=0pt, text=\tc] at (\x, 2.34) {set \s};
  }
  \draw[wbflow] (6.8, 1.29) -- (n5.north)
    node[pos=0.5, left=3pt, inner sep=0pt] {\textbf{1.}~evict};
  \draw[wbflow] (n7.north) -- (7.4, 1.29)
    node[pos=0.5, right=3pt, inner sep=0pt] {\textbf{2.}~prefetch};
\end{tikzpicture}%
}
\begin{figure}[!ht]
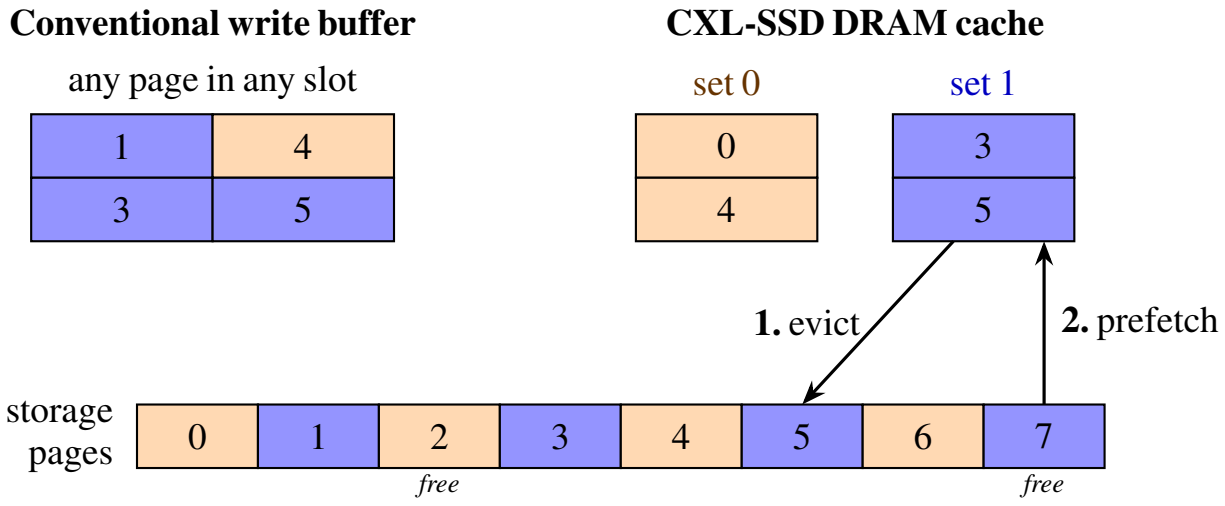

\centering
\wbfigure
\caption{\textbf{Write buffering on CXL-SSDs.}
Unlike a conventional write buffer (left), a hardware-managed
device cache (right) constrains placement by device address.
Shading indicates cache sets. Evicting page 5 frees a cache
slot but not its storage address; among the free storage pages
shown, only page 7 maps to the vacated slot's set.}
\label{fig:write-buffer}
\end{figure}

\stitle{The device cache constrains write buffering}
\label{sec:write-buffer-challenges}
Figure~\ref{fig:write-buffer} illustrates two constraints of using
a hardware-managed device cache as a write buffer.
A conventional software-managed write buffer, such as the host
page cache, can buffer data for any storage address in any
available slot. In contrast, each page in the CXL-SSD cache
is associated with a specific device address, which also
determines its cache set.

\emph{Replenishing writable space.}
Evicting a full page frees its cache slot, but not its
device address. To make additional space available for
out-of-place writes, the file system must also fetch a page
containing free space. Figure~\ref{fig:write-buffer} illustrates
this with the eviction of page 5 followed by the prefetch
of free page 7.

\emph{Respecting cache associativity.}
An eviction frees a slot only in the victim's cache set.
In Figure~\ref{fig:write-buffer}, even addresses map to set 0
and odd addresses to set 1. Fetching free page 7 occupies
the slot vacated by page 5, whereas fetching free page 2
would instead displace page 0 or page 4, potentially evicting
a page that the file system is still using.
Thus, replenishing writable space without unintended evictions
requires accounting for the device's cache organization.

%% file: overview.tex
\section{Overview}
\label{sec:overview}
\label{sec:goals}

\begin{figure}[t]
\centering
\includegraphics[width=0.95\columnwidth]{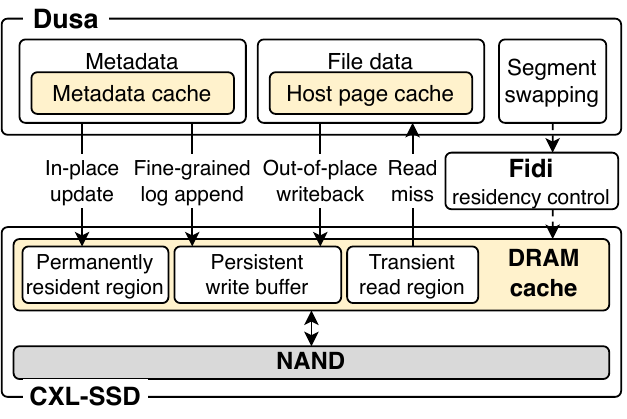}
\caption{\sys architecture. The device cache holds a persistent write
buffer, a permanently resident region,
and a transient read region. \softcontrol improves control over the
residency of these regions.}
\label{fig:architecture}
\end{figure}

\sys is a residency-aware file system for CXL-SSDs. It has three
\emph{design goals}: (G1) low-latency persistent writes, by directing
writes to resident pages; (G2) high sustained write throughput, by
approaching the device's bulk page-replacement bandwidth rather than
waiting for individual NAND accesses; and (G3) low metadata write
amplification, by aggregating small updates before page-granular
writeback to NAND. \sys achieves these goals through three key ideas.

\stitle{Allocate for residency, not sequentiality}
Out-of-place updates give \sys the freedom to choose where to write.
Rather than allocating contiguous free space for sequential writes,
\sys allocates free space on resident pages, buffering updates at their
final device addresses.
To achieve high write bandwidth, \sys groups contiguous blocks into large segments,
and \emph{swaps} segments from DRAM to NAND in the background:
writing segments to NAND and bringing in segments with free space to DRAM.
Unlike
segment cleaning, swapping can make fragmented free space available
for fast writes without relocating live file data.

\stitle{Organize file-system updates around residency}
\sys organizes metadata updates to avoid accessing non-resident pages:
it appends small log entries to resident free space and reserves cache
capacity for the few metadata structures (such as the superblock) that require
in-place updates. It packs
log entries from different files into shared pages to use the write
buffer efficiently and reduce NAND write amplification. \sys exploits
read locality primarily in host DRAM, leaving device DRAM available
for persistent writes.

\stitle{Control residency in software}
Even with proactive prefetching and eviction, the device may evict pages
that \sys intends to keep resident. We develop \softcontrol, a
software-based residency manager that enables \sys to track cache
contents and choose eviction victims on unmodified devices. \sys's
architecture is effective without \softcontrol; \softcontrol improves
its performance by preventing unintended evictions under the device
assumptions described in \sref{sec:fidi}.

\stitle{Architecture}
Figure~\ref{fig:architecture} shows how \sys realizes these ideas.
\sys accesses the device using CPU loads and stores (solid arrows).
The \emph{persistent write buffer} holds resident segments from which
\sys allocates file data and metadata log entries. The \emph{Permanently Resident Region} holds fixed-address structures that \sys intends to keep
resident: the superblock, journals, and inode tables.
A metadata operation appends a small entry to a shared log page in the
write buffer and advances the inode's tail in place in the Permanently
Resident Region. The
\emph{transient read region} services reads of non-resident pages.
Host DRAM holds the file page cache and metadata indexes.
Segment swapping chooses which segments enter and leave the cache, and
\softcontrol admits and evicts their pages (dashed arrows).
We describe how \sys manages the buffer and organizes its file-system
operations (\sref{sec:design}), followed by how \softcontrol improves
residency control (\sref{sec:fidi}).

%% file: dusa.tex
\section{\sys}
\label{sec:design}
\label{sec:filesystem}

We present \sys, a residency-driven file system for CXL-SSDs.
We describe \sys's management of the persistent write buffer,
file-system organization, reclamation, and recovery, followed by
its implementation. Throughout this section, \sys tracks intended
cache residency; \sref{sec:fidi} describes how \softcontrol
enables precise control over actual residency.

\subsection{Persistent Write Buffer}
\label{sec:cache-management}
\label{sec:persistent-write-buffer}

The persistent write buffer enables \sys to provide both
low-latency persistent writes and high sustained write throughput.
It consists of segments that \sys intends to keep resident,
from which it allocates free space for incoming writes.
The challenge is to replenish this free space efficiently
as foreground writes consume it.

As discussed in \sref{sec:challenges}, evicting a full page
from the device cache frees a cache slot but not its device
address. \sys must therefore bring pages containing free
space into the cache to replenish the write buffer.

\stitle{Segments and allocation}
\sys manages residency at segment granularity and allocates
space within segments at finer granularity. Each \emph{segment}
is a contiguous range of device pages that \sys fetches and
evicts together. Larger segments improve bulk-transfer efficiency,
while smaller segments provide finer control over residency.
\sys tracks each segment's free space and intended residency
in host DRAM and allocates only from segments marked resident. Free
space arises from unused storage and from overwrites, truncations, and
deletions (\sref{sec:fs-gc}). Freed space in a resident segment can be
reused immediately; space elsewhere becomes allocatable when the segment
is fetched.
Thus, short-lived data may be overwritten before reaching NAND,
and \sys can reuse fragmented free space within resident segments
without relocating live file data.

\stitle{Coordinating accesses and swaps}
Foreground reads and writes can proceed concurrently with
background segment swaps. \sys coordinates them by pinning
write-buffer pages during accesses and swapping out a segment
only when none of its pages are pinned. The allocator returns
pages already pinned. A previously allocated page can be pinned
only if its segment is marked resident and is not being swapped
out. \sys unpins pages when their accesses complete.
Without \softcontrol, hardware cache conflicts may still
displace pinned pages.

\stitle{Replenishing free space}
When resident free space falls below a threshold, \sys initiates
background segment swaps.
A swap replaces a resident segment with a non-resident segment
containing more free space. \sys selects swaps by their
\emph{yield}: the net increase in resident free space, calculated
as the incoming segment's free space minus the outgoing segment's.
\sys skips swaps below a minimum yield unless writers are waiting.
Neither segment needs to be empty.

To initiate a swap, \sys atomically checks that the outgoing
segment has no pinned pages and marks it as leaving the cache,
preventing further allocations and pins. \sys then evicts the
segment and fetches the incoming one, making its free space
allocatable only after the fetch completes. The device performs
all data movement; file mappings remain unchanged.

\sys keeps multiple swaps outstanding to utilize device bandwidth
while foreground writes proceed in other resident segments.
Starting swaps before free space is exhausted hides NAND latency
as long as replenishment keeps up with consumption. Otherwise,
writers wait, and sustained write throughput is limited by
both swap bandwidth and yield.

\stitle{Swapping without \softcontrol}
\sys's allocation and swapping policies do not require exact
knowledge of cache contents. Without \softcontrol, \sys treats
the cache as fully associative, tracking which segments should
be resident. It performs swaps using eviction and prefetch
commands or by having helper threads access incoming pages.
However, the device's set-associative organization may cause
unintended evictions, resulting in a discrepancy between intended
and actual residency. Subsequent accesses to displaced pages
incur cache misses but remain correct.
\softcontrol accounts for the device's
set organization and enables more precise swaps
(\sref{sec:fidi}). We evaluate both variants without \softcontrol
in \sref{sec:fidi-ablation}.

\subsection{File-System Organization and Operations}
\label{sec:fs-organization}
\label{sec:other-regions}
\label{sec:fs-operation}

Constructing a write buffer is not sufficient to achieve low-latency
file-system operations: an update to an old metadata page could still
incur NAND latency. \sys therefore organizes its persistent writes to
use either resident free space or structures intended to remain
resident. It maintains volatile file-offset-to-page indexes and
name-indexed directory entries in host DRAM, avoiding device reads
when looking up cached metadata.

\stitle{Metadata organization}
\sys records metadata changes in fine-grained per-inode logs,
allowing updates to different inodes to proceed independently.
Most metadata updates append new log entries allocated from
the write buffer. However, some structures, including the
superblock, journals, and inode tables, reside at fixed device
addresses and require in-place updates.
\sys fetches these
structures at mount and excludes their segments from write-buffer
victim selection.
The Permanently Resident Region can grow or shrink by exchanging
free segments with the write buffer. Without \softcontrol,
these segments may still be displaced by hardware cache conflicts.

\stitle{Packed, backward-linked logs}
\label{sec:fs-logs}
Allocating separate log pages for each inode wastes resident
space when pages are sparsely populated. Moreover, evicting
a partially modified log page incurs a full-page NAND write.
\sys packs log entries from different inodes into shared pages,
improving cache utilization and reducing write amplification.

Conventional forward-linked logs require modifying an existing
log page when extending the log. If that page is no longer
resident, the append incurs a cache miss.
\sys instead links log entries \emph{backward}: each new entry
points to its predecessor, and appending updates only the new
entry and the inode's tail. The inode resides in the Permanently
Resident Region. During a backward traversal, newer entries
are encountered first, allowing superseded entries to be skipped.

\stitle{Metadata operations}
A metadata operation appends and persists log entries for the
affected inodes, then commits by advancing their log tails.
Operations involving multiple inodes, such as \texttt{rename},
use a small undo journal. Log appends target the persistent
write buffer, while updates to log tails and journals target
the Permanently Resident Region.
Metadata operations are durable when
the system call returns. Some updates can safely modify an existing
entry in place, such as invalidating a directory entry on
\texttt{unlink}. \sys attempts to pin that entry's page; if successful,
it updates the entry and unpins the page. Otherwise, it appends a new
entry. This avoids deliberately accessing a non-resident page just to
perform an in-place update.

\stitle{File data operations}
File writes initially modify the volatile host page cache,
where repeated writes coalesce. On writeback or \texttt{fsync()},
\sys allocates pages in the persistent write buffer and copies
and persists dirty data. It then appends a log entry recording
the file offset, new pages, and file size, and commits by
advancing the inode's tail. Superseded data pages can then be
freed.

Reads that hit the host page cache need not access the device.
On a host cache miss, \sys uses its file index to locate the
requested pages. It fetches non-resident pages through the
transient read region before copying them to the host page
cache. With \softcontrol, these fetches do not displace pages
in the other two regions under the access contract
(\sref{sec:fidi}).

\subsection{Reclamation and Recovery}
\label{sec:fs-gc}

\stitle{Reclaiming data and metadata}
Overwrites, truncations, and deletions make data pages and log entries
obsolete. Once the update superseding a data page commits, \sys frees
it by updating the allocator's state in host DRAM, without accessing
the page itself. \sys can reuse these holes directly once their
segments are resident, avoiding file-data relocation to consolidate
free space.
Reclaiming an obsolete log entry requires unlinking it from
its log. \sys records obsolete entries in host DRAM.
A background cleaner waits until the newer entry pointing to
the obsolete entry is resident, then updates its pointer to
skip the obsolete entry. Only after this update is persistent
can \sys reclaim the obsolete entry's space.

Packing also scatters an inode's entries across shared pages, increasing
read amplification when walking its log. A background compactor
rewrites such a log as a new chain in resident space, using the inode's
cached metadata rather than reading old log pages. Once the new chain
is persistent, \sys atomically switches the inode's tail.
Thus, \sys
still cleans and compacts metadata logs, but does not need to relocate
live file data to replenish the write buffer.

\stitle{Recovery}
\label{sec:fs-recovery}
\sys persists its superblock, logs, journals, inode tables, and a
segment table recording whether each segment is free, holds file data,
or holds logs. It rebuilds the remaining state at mount, using the
same path for clean mounts and recovery. \sys rolls back uncommitted
journal transactions, prefetches the log segments identified in the
segment table, and walks the logs backward in parallel to reconstruct
metadata indexes and allocation state.
\sys does not need to reconstruct the contents of the previous
persistent write buffer. It rebuilds its volatile allocation
state from persistent metadata and replenishes the write buffer
as writes need space. Thus, rebuilding file-system state does
not require reading file data (\sref{sec:recovery-overhead}).

\subsection{\sys Implementation}

We implement \sys as a Linux kernel module in about 40K lines of C,
building on NOVA~\cite{nova}. \sys maps the CXL-SSD into the kernel's
address space and accesses it using loads and stores. It implements
packed logs with a slab allocator. The segment size is configurable;
on CMM-H we use 2~MB segments, which support bulk transfers and match
the SSD's garbage-collection granularity.

\sys partitions segment allocation state among CPUs, so allocations,
frees, and pins on different CPUs do not contend on a global lock.
When all CPUs have sufficient free space, background threads select
high-yield swaps across segments. Under local space pressure, a CPU
selects the best available swap among its own segments instead of
searching globally. With \softcontrol, this partitioning respects
segment sets (\sref{sec:fidi}).

On CMM-H, \sys reserves one way per cache set (6\,GB) for transient reads.
The Permanently Resident Region grows on demand and stays below 1\,GB in our experiments.
The rest of the cache is the write buffer.
\sys swaps segments when resident free space falls below 20\%,
skipping swaps that yield less than 25\% of a segment.
One background thread drives the swaps with the eviction and prefetch commands
or with prefetch alone, and eight helper threads do so when neither
command is available (\sref{sec:fidi}).

Device-specific code is isolated in backends for CMM-H (Linux 6.18)
and Cylon~\cite{cylon} (Linux 6.4). A user-space broker issues Samsung's
cache-control library commands on behalf of the kernel module. We
added prefetch and eviction commands to the Cylon emulator.

%% file: fidi.tex
\section{\softcontrol: Software-Based Residency Control}
\label{sec:fidi}
\label{sec:implementation} %

\sys benefits from keeping its intended write locations resident,
but hardware-managed replacement can undermine its decisions. For
example, fetching a segment can displace the page containing a
directory's latest log entries, making the next create wait for NAND.
Even with explicit eviction, removing a page makes room for a new
page only in the same cache set. \softcontrol enables software to
track residency and choose eviction victims without modifying the
device's firmware.

\subsection{Controlling a Hardware-Managed Cache}

\stitle{Device requirements}
\softcontrol targets persistent, set-associative page caches that
fill on demand. It needs (1) knowledge of the cache organization
(page size, associativity, and address-to-set mapping), and (2) a way
to choose eviction victims: either an explicit eviction command or a
predictable replacement policy that software can steer, such as LRU.
If not documented, the organization and policy can be learned
offline using timing-based techniques~\cite{maurice-llc,eviction-sets,
abel-reineke,cachequery}.

\stitle{Key idea}
\softcontrol exploits three properties of these caches:
(1) software chooses what enters the cache, using loads or prefetch
commands; (2) software can choose what leaves, using eviction commands
or steering the replacement policy; and (3) accessing a resident page
does not itself change the contents of a demand-filled cache
(a property called \emph{inertia} by StealthMem~\cite{stealthmem}).
For example, under LRU, software can make a particular page the next
eviction victim by touching the other pages in its set before fetching
a new page~\cite{reload-refresh}. Hardware still performs replacement;
software determines its victim.

These properties enable an access contract: \softcontrol explicitly
admits pages, chooses victims when necessary, and the client accesses
only admitted pages.
Starting from a known cache state, and in the absence of
device-initiated residency changes or uncontrolled accesses,
\softcontrol can track the exact contents of the cache by
recording admissions and evictions.
\sys naturally fits the contract: it allocates from resident segments,
coordinates writes with swaps, prefetches fixed-address metadata, and
explicitly fetches non-resident pages before accessing them.

\stitle{Shadow cache directory}
\softcontrol maintains a directory in host DRAM recording which pages
occupy each cache set. It updates the directory on admissions and
evictions rather than probing the cache or tracking LRU order on every
access. Given the mapping and directory, software can determine whether
a set has room, which pages compete for its slots, and which victim to
select. The mechanism is not specific to \sys: other clients that
follow the same contract can use \softcontrol.

\subsection{Applying Residency Control to \sys}
\label{sec:fidi-dusa}

\begin{figure}[t]
\centering
\includegraphics[width=0.95\columnwidth]{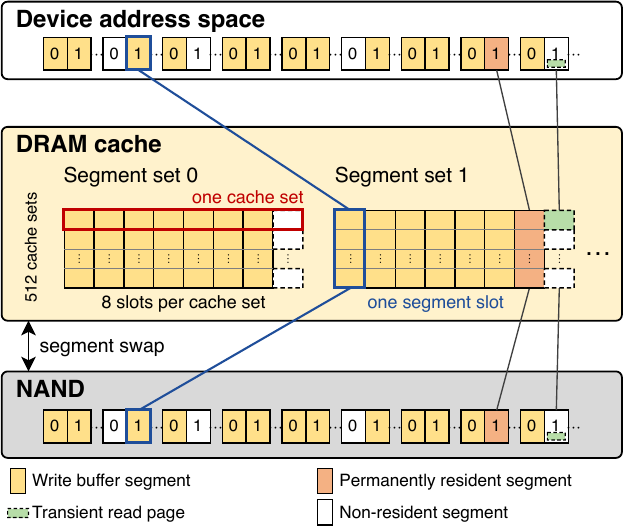}
\caption{\textbf{From page sets to segment sets.} The top and bottom
show the same logical segments; labels 0 and 1 identify their segment
sets. A cache set (red) holds competing pages. A segment occupies one
slot in each of several cache sets; these slots together form a segment
slot (blue). A swap exchanges two segments of the same segment set,
leaving other segments undisturbed.}
\label{fig:cache-org}
\end{figure}

\stitle{Segment sets}
\softcontrol controls individual pages, whereas \sys swaps segments.
To apply the cache organization to segments, \sys chooses a segment
size such that each segment's pages map to distinct cache sets and
segments form groups with identical sets within a group and disjoint
sets across groups (Figure~\ref{fig:cache-org}). We call each group of
cache sets a \emph{segment set}. A resident segment occupies one way
in each of these sets; together, these ways form a \emph{segment
slot}. Thus, only segments of the same segment set compete for the
same segment slots.

\stitle{Set-aware swapping}
\sys pairs outgoing and incoming segments from the same segment set.
With explicit commands, evicting the outgoing segment frees exactly
the cache slots needed by the incoming segment. Under the access
contract and device assumptions, no unrelated page is displaced.
Swaps in disjoint segment sets can proceed in parallel; those within
one segment set must be coordinated. \sys partitions whole segment sets
among CPUs, so their allocation state respects these constraints.

\stitle{Devices without cache-control commands}
\softcontrol can also steer replacement with CPU loads when a device
lacks explicit commands. With prefetch but no eviction (e.g.,
SK hynix's ITME~\cite{itme}), helper threads touch the pages to retain
and then prefetch incoming segments. With neither command, helpers
also load the incoming pages. To replace several segments within a
segment set, \sys first establishes an LRU victim order by touching
pages, then fetches the incoming segments in that order. It excludes
other file-system accesses to that segment set while the batch is in
progress. Unlike explicit commands, these approaches consume CPU cycles
and reach a lower swap bandwidth (\sref{sec:sensitivity-study}).

\stitle{Isolating the other regions}
\sys reserves a segment slot for each segment in the Permanently Resident Region;
these slots are excluded from write-buffer swaps. The region grows
one segment at a time, so only some segment sets contain such segments
(orange in Figure~\ref{fig:cache-org}). Reads, by contrast, can target
any device address, so \sys reserves slots in every cache set for
transient reads. A read fetches its page into a reserved slot (green)
and the page remains there until the slot is needed again. Set-aware
replacement ensures that these reads do not displace the Permanently Resident Region or write buffer under the access contract.

\stitle{Device-initiated residency changes}
Exact residency tracking assumes that the device does not independently
change the cache contents. Our CMM-H firmware fetches only the pages
requested by the host; other devices may prefetch on their own.
If such a prefetch displaces a page that \softcontrol records as
resident, a subsequent access to that page misses and may displace
another intended resident page.
Under LRU, if interference ceases and the intended contents
remain unchanged, accessing all intended resident pages in a
set brings them back into the cache. For a fully occupied set,
this restores its intended contents, since the client never
accesses unsolicited pages.
This temporary loss of control affects
performance, not file-system semantics (\sref{sec:device-changes}).

\subsection{\softcontrol Implementation}

\stitle{Characterizing the cache organization}
CMM-H documents its page size, associativity, and LRU
replacement~\cite{cmm-h-arxiv}, but not its address-to-set mapping.
We exploit the large latency difference between cache hits and misses
(Table~\ref{tab:cmmh-performance}). Starting from empty sets, we fetch
nine pages and reload the first after flushing its CPU cacheline. The
reload misses if all nine pages map to the same eight-way set. We
vary one address bit of the ninth page at a time; the bits that remove
the conflict identify the set index. The resulting mapping is described
in \sref{sec:cxl-ssd}. More than 1,100 tests across the device agree
with this mapping and eight-way LRU replacement. Further tests show
that our device fetches only host-requested pages. These results apply
to the firmware we tested; other revisions may differ.

\stitle{Recovery}
\softcontrol's shadow directory is volatile. On CMM-H, a power loss
or host reboot resets the device cache to an empty state; initializing
an empty shadow directory therefore restores exact tracking before
\sys starts admitting pages again.

\stitle{Use of coding agents}
The authors designed \sys and \softcontrol,
decided what to implement and measure, and implemented
the system with the assistance of coding agents. The authors
reviewed the resulting code and validated it with file-system
correctness tests.

%% file: evaluation.tex
\section{Evaluation}
\label{sec:evaluation}

We seek to answer the following questions:
\begin{compactitem}
  \item How does \sys compare with other file systems and a
  log-structured file system that prefetches its next segment on CMM-H? (\sref{sec:cmmh-end-to-end}, \sref{sec:f2fs-plus})
  \item How does \sys compare with state-of-the-art CXL-SSD file systems on emulated CXL-SSDs? (\sref{sec:emulated-end-to-end})
  \item How much write amplification occurs at the host-level and the device-level? (\sref{sec:wa})
  \item How does \softcontrol contribute to \sys's performance? (\sref{sec:fidi-ablation})
  \item How accurately does \softcontrol control residency and how robust is it to
  residency changes that the device makes on its own? (\sref{sec:inaccurate-fidi})
  \item How do device DRAM size, NAND bandwidth, and hardware control interfaces affect \sys's performance? (\sref{sec:sensitivity-study})
  \item How expensive is \sys recovery? (\sref{sec:recovery-overhead})
\end{compactitem}

\subsection{Experimental Setup}
\label{sec:exp-setup}

\stitle{Hardware setup}
We evaluate \sys on two platforms. For the main experiments, we
use the CMM-H described in \sref{sec:cxl-ssd}.
Its host runs Linux 6.18 on a single Intel Xeon 6787P with 86 cores,
SMT disabled, and 503\,GB of memory.

For the comparison with ByteFS and the studies of write amplification
and SSD bandwidth, we use a CXL-SSD emulated with Cylon~\cite{cylon}
on a dual-socket Intel Xeon Platinum 8380 host
with 40 cores per socket.
ByteFS requires a CXL-SSD with modified firmware so an emulation is the
only way to run it, and an emulated CXL-SSD gives us some internal
metrics we cannot get from the real hardware, like DRAM cache
hit addresses.
The guest has 112\,GB of memory and 40 vCPUs,
each pinned to a physical core. We configure Cylon to expose 64\,GB of flash through
\texttt{CXL.mem} and use 3.2\,GB of remote NUMA memory for the
device DRAM cache, approximating CMM-H's 1:20 DRAM-to-flash ratio.
Compared with CMM-H, remote NUMA memory has a lower cache-hit latency
(164 vs.\ 597\,ns) and higher read/write bandwidth (55.5/54.5 vs.\
24.0/13.7\,GB/s), which makes the emulation optimistic.

\begin{figure*}[t]
  \centering
  \includegraphics[width=\textwidth]{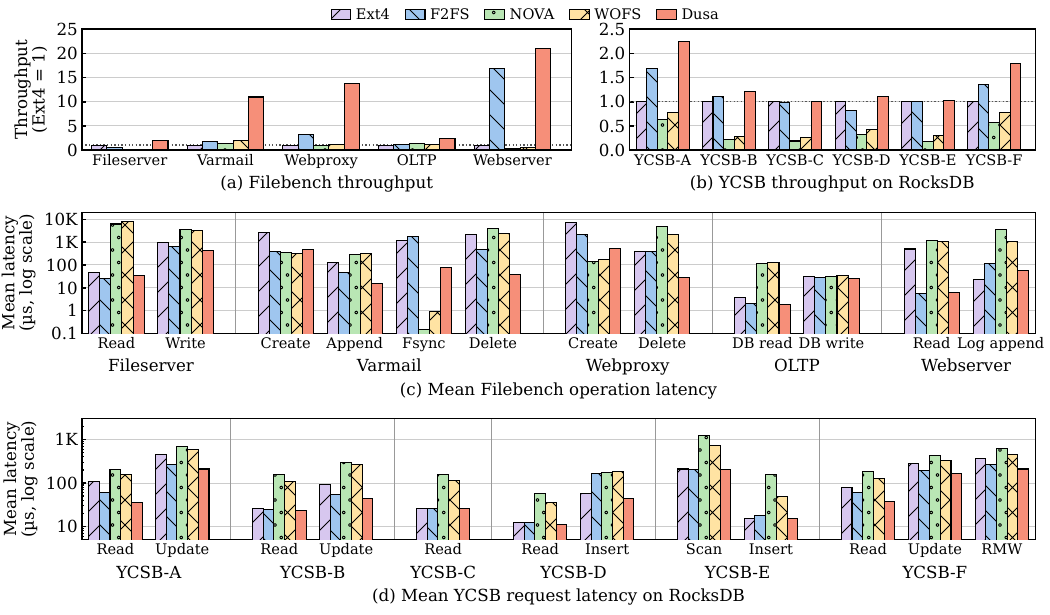}
  \vspace{-12pt}
  \caption{Filebench and YCSB throughput and latency results on CMM-H.
  (a, b) Throughput relative to Ext4. (c, d) Mean operation latency;
  lower is better, and the y-axis is logarithmic.}
  \label{fig:cmmh-end-to-end}
\end{figure*}

\stitle{Baselines}
On CMM-H, we compare \sys with Ext4~\cite{ext4},
F2FS~\cite{f2fs}, NOVA~\cite{nova}, and
WOFS~\cite{wofs}. Ext4 and F2FS are conventional block file
systems that use CMM-H as a block device, exposed by Linux's
persistent-memory driver, with
buffered I/O. We ported NOVA and WOFS, two persistent memory file
systems, from Linux 5.1 to Linux 6.18 so they can run on CMM-H
through DAX. We also compare \sys with F2FS+, a variant of F2FS that
we modified to prefetch each segment before writing to it and to
disable in-place updates, so that its writes land in resident pages
(\sref{sec:f2fs-plus}).

In emulation, we compare \sys with ByteFS~\cite{bytefs}, which
uses custom device firmware to manage a cacheline-granular write log
in device DRAM. We run ByteFS under Linux 5.1 with its own device
emulator~\cite{bytefs-github} and match its capacity, DRAM size, and
NAND configuration to Cylon's.
Both emulators emulate device DRAM with remote NUMA memory, so an access to device DRAM costs the same on both.
ByteFS uses the device DRAM as a write log instead of a cache, so it has no cache misses on the device.
We measure the NAND bandwidth of both emulated devices and find them close:
2.81\,GB/s for reads on both, and 1.41\,GB/s (Cylon) and 1.38\,GB/s (ByteFS's emulator) for writes.

\stitle{Workloads}
We use Filebench~\cite{filebench} and YCSB~\cite{ycsb} to evaluate the
performance of \sys. Table~\ref{tab:workload-config} summarizes the
workload configurations.
The five Filebench workloads span metadata-intensive, read-heavy, and
write-heavy access patterns. The dataset
is 128\,GB on CMM-H and 32\,GB on emulated CXL-SSDs.
For each run, we populate a freshly formatted file system
and then sync the file system before measurement.

The YCSB workloads (A--F) run on RocksDB~\cite{rocksdb}
with the write-ahead log enabled and per-operation sync disabled, reflecting
common deployment settings.
The dataset contains 128M records on CMM-H and 32M on emulated CXL-SSDs, each with
a 23-byte key and a 1,000 B value.
Before each measurement, we populate one RocksDB database,
wait for background compaction to quiesce, and sync the file system.
We then measure 10M operations across 40 threads.

\begin{table}[t]
\centering
\caption{Workload configurations.}
\label{tab:workload-config}
\footnotesize
\setlength{\tabcolsep}{3pt}
\begin{tabular*}{\columnwidth}{@{\extracolsep{\fill}}ll@{}}
\toprule
\textbf{Workload} & \textbf{Description} \\
\midrule
Varmail & 16 KB file size, 40 threads, 60 seconds \\
Fileserver & 128 KB file size, 40 threads, 60 seconds \\
Webproxy & 16 KB file size, 40 threads, 60 seconds \\
Webserver & 16 KB file size, 40 threads, 60 seconds \\
OLTP & 10 MB file size, 37 shadow, 2 dbwr, 1 lgwr, 60 seconds \\
YCSB & 1,000 B values, Zipfian (latest for D), 10M operations \\
\bottomrule
\end{tabular*}
\end{table}

\subsection{Comparison on CMM-H}
\label{sec:cmmh-end-to-end}

We compare \sys with Ext4, F2FS, NOVA, and WOFS on CMM-H using
Filebench and YCSB. We report throughput and mean operation latency
for each workload.

\stitle{Filebench}
Figures~\ref{fig:cmmh-end-to-end}(a) and (c)
show Filebench throughput and mean operation latency. Across the
five workloads, \sys's geometric-mean throughput is 6.8$\times$ that
of Ext4, 3.0$\times$ that of F2FS, 12.7$\times$ that of NOVA, and
10.4$\times$ that of WOFS.
Against the fastest of the four baselines on each workload, \sys's
geometric-mean throughput is 2.6$\times$.
Residency-directed write placement particularly benefits
latency-sensitive workloads. On Varmail, the baselines' synchronous
appends can stall on NAND fetches for both data and metadata pages.
By directing these updates to resident pages, \sys reduces append
plus \texttt{fsync} latency from 278--1,857\,$\mu$s to 95\,$\mu$s.
Similarly, residency-aware metadata updates reduce the latency of
a Webproxy delete from 390--5,100\,$\mu$s to 28\,$\mu$s.
These reductions in operation latency translate into higher
application throughput.

\sys also benefits read-intensive workloads by caching file data
in host DRAM. NOVA and WOFS access file data through DAX, exposing
reads to device-cache misses. On Webserver, for example, a read
averages more than 1\,ms on NOVA and WOFS, compared with
6\,$\mu$s on \sys.

Fileserver shows the benefit of swapping pages in bulk.
Its writes are not synchronous, so \sys and the block file systems are bound by writeback bandwidth:
Linux throttles writers once dirty pages in the host page cache approach the configured limit
(20\% of dirtyable memory by default), so the faster a file system writes dirty pages back,
the sooner writers resume.
\sys swaps segments in the background, so the device moves pages between DRAM and NAND in bulk,
at 0.91\,GB/s, close to the device's limit of 0.94\,GB/s (Table~\ref{tab:cmmh-performance}).
Ext4 and F2FS move pages only through the demand misses of a
few writeback threads and write to NAND at only 0.24 and 0.14\,GB/s.

Not every operation is faster on \sys. On Fileserver, a read takes
36\,$\mu$s on \sys versus 26\,$\mu$s on F2FS, partly because
\sys persists the file's access time while F2FS defers this update.
On Webserver, an append to the shared log takes 40\,$\mu$s on
\sys versus 17\,$\mu$s on Ext4. However, \sys completes
22$\times$ as many appends per second as Ext4, increasing
contention on the shared file: an append spends 91\% of its
time waiting for its lock.

\stitle{YCSB on RocksDB}
Figures~\ref{fig:cmmh-end-to-end}(b) and (d)
show YCSB throughput and mean request latency. Across A--F, \sys's
geometric-mean throughput is 1.33$\times$ that of Ext4, 1.18$\times$
that of F2FS, 4.4$\times$ that of NOVA, and 3.2$\times$ that of WOFS.
As on Fileserver, the gains over the block file systems come from
writeback: RocksDB does not sync each update, so its writes reach the
device when the host page cache writes them back.
The gains are therefore largest on the two write-heavy workloads,
A (50\% reads and 50\% updates) and F (50\% reads and 50\% read-modify-writes),
where \sys delivers 1.33$\times$ the throughput of F2FS.

\subsection{Comparison with F2FS with Segment Prefetch}
\label{sec:f2fs-plus}
A straightforward way to keep writes resident is to let a log-structured block
file system prefetch its next segments.
We extend F2FS so that each log prefetches
its next segment using the prefetch command provided by the device,
and we disable in-place updates
so that every write lands in a prefetched segment.
We call this variant F2FS+.
On Filebench (Table~\ref{tab:f2fs-plus}), at least 99.2\% of F2FS+'s
accesses to CMM-H hit the device cache, yet
throughput improves by only 1.0--1.8$\times$ over the default F2FS,
and \sys remains 1.2--3.8$\times$ faster.

Despite its high device-cache hit rate, F2FS+ retains three
software bottlenecks that limit its performance.
First, F2FS+ still writes each segment sequentially,
so threads that write to the same log compete for its lock;
on Varmail they spend over a third of their time waiting for it.
\sys lets threads write concurrently to resident segments.
Second, F2FS+ takes synchronous checkpoints inside file creation, deletion, and writes.
Once F2FS has cached more than a fixed number of node addresses,
each of these operations starts a checkpoint
when the dirty metadata pages exceed a fixed number, and waits for it.
A checkpoint is in progress for 83\% of the run on Fileserver and 45\% on Webproxy.
Both thresholds are constants in F2FS (100K node addresses and 4K dirty metadata pages),
and the default F2FS checkpoints as often (80\% and 49\% of the run).
\sys avoids checkpoints using per-inode logging.
Third, F2FS+ does more work inside the metadata critical path.
On Webproxy, for example, in addition to waiting for a checkpoint,
each create operation searches the directory's hash table,
and updates the node address table while it holds the directory lock.
F2FS+ completes 17K creates per second, whereas \sys completes 64K.
Even with prefetching, F2FS+ writes back to NAND at only 0.18\,GB/s
on Fileserver, 19\% of the device's bulk replacement bandwidth,
whereas \sys reaches 0.91\,GB/s.

\begin{table}[t]
\centering
\caption{Filebench throughput of F2FS and a variant of F2FS that prefetches its next segment
in Kops/s on CMM-H, with the device DRAM hit rate in parentheses, and \sys's speedup over F2FS+.}
\label{tab:f2fs-plus}
\footnotesize
\setlength{\tabcolsep}{3pt}
\begin{tabular*}{\columnwidth}{@{\extracolsep{\fill}}lrrr@{}}
\toprule
\textbf{Workload} & \textbf{F2FS} & \textbf{F2FS+} & \textbf{\sys/F2FS+} \\
\midrule
Varmail    & 112   (\phantom{0}9.4\%) & 198   \phantom{0}(99.5\%) & 3.5$\times$ \\
Fileserver & 167   (35.8\%)           & 204   \phantom{0}(99.7\%) & 3.0$\times$ \\
Webproxy   & 290   (57.5\%)           & 317   \phantom{0}(99.2\%) & 3.8$\times$ \\
Webserver  & 4,025 (\phantom{0}4.7\%) & 4,141 (100.0\%)           & 1.2$\times$ \\
OLTP       & 154   (18.5\%)           & 253   \phantom{0}(99.8\%) & 1.3$\times$ \\
\bottomrule
\end{tabular*}
\end{table}

That F2FS+ loses to \sys shows that \sys is more than a log-structured file system augmented
with device-aware prefetching.
\sys's advantage comes from organizing allocation and metadata updates
around residency, so that writers proceed concurrently and do not wait
for checkpoints.

\subsection{Comparison on Emulated CXL-SSDs}
\label{sec:emulated-end-to-end}
We compare \sys and ByteFS on emulated CXL-SSDs
using Filebench and YCSB (Figure~\ref{fig:bytefs}).

\stitle{Filebench}
Across the five workloads, \sys delivers 2.4$\times$ the geometric-mean
throughput of ByteFS, from 2.0$\times$ on Webserver to 3.2$\times$ on
Webproxy. ByteFS modifies the device firmware to turn
small in-place writes into appends to a global
write log in device DRAM, and it sends large data writes directly to the SSD
through an NVMe interface~\cite{bytefs}. This design has three overheads that \sys
avoids. First, the firmware must map every log entry to its
final location, so each create or delete also updates the device's mapping
tables (i.e., IMT/CMT). \sys writes metadata into resident pages at
their final device addresses, which needs no mapping. Second, all
appends to the global log are serialized, so concurrent threads wait
for one another. Third, ByteFS
allocates space and logs for each buffered append and writes large
data through NVMe, whereas \sys defers allocation and logging until
writeback and then writes into device DRAM. A Fileserver write thus
takes 2.44\,ms on ByteFS versus 1.25\,ms on \sys.

\stitle{YCSB on RocksDB}
Across A--F, \sys delivers 1.4$\times$ the geometric-mean throughput
of ByteFS. Similar to Filebench, the gains are largest on workloads
that contain write operations (A, B, D, and F).
\sys's advantages are smaller on read-only C
and scan-heavy E because both systems serve reads from the
host page cache.

\definecolor{dusabar}{RGB}{247,147,130}
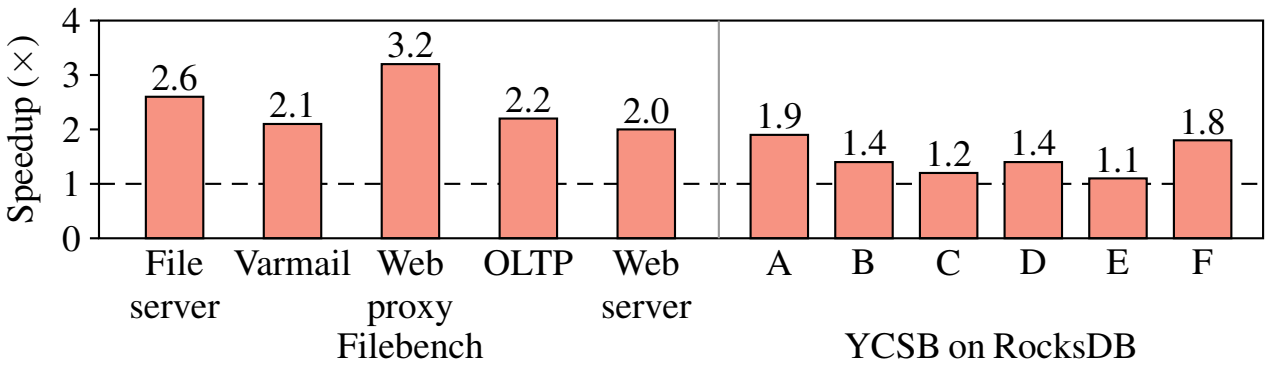
\begin{figure}[t]
\centering
\begin{tikzpicture}[x=1cm, y=0.36cm, font=\scriptsize]
  \draw[densely dashed] (0, 1) -- (7.7, 1);
  \foreach \x/\v/\l in {
      0.50/2.6/{File\\server}, 1.28/2.1/Varmail, 2.06/3.2/{Web\\proxy},
      2.84/2.2/OLTP, 3.62/2.0/{Web\\server},
      4.50/1.9/A, 5.06/1.4/B, 5.62/1.2/C, 6.18/1.4/D, 6.74/1.1/E,
      7.30/1.8/F} {
    \draw[fill=dusabar] (\x-0.19, 0) rectangle (\x+0.19, \v);
    \node[anchor=south, inner sep=1pt] at (\x, \v) {\v};
    \node[anchor=north, align=center, inner sep=2pt] at (\x, 0) {\l};
  }
  \draw (0, 0) rectangle (7.7, 4);
  \draw[black!40] (4.1, 0) -- (4.1, 4);
  \foreach \y in {0, 1, 2, 3, 4}
    \draw (0, \y) -- (-0.06, \y) node[anchor=east, inner sep=1.5pt] {\y};
  \node[rotate=90, anchor=south, inner sep=0pt] at (-0.38, 2)
    {Speedup ($\times$)};
  \node[anchor=north, inner sep=0pt] at ([yshift=-0.62cm] 2.06, 0) {Filebench};
  \node[anchor=north, inner sep=0pt] at ([yshift=-0.62cm] 5.9, 0)
    {YCSB on RocksDB};
\end{tikzpicture}
\caption{Throughput of \sys relative to ByteFS on emulated CXL-SSDs.}
\label{fig:bytefs}
\end{figure}

\subsection{Write Amplification (WA)}
\label{sec:wa}

We measure WA at two levels on the emulated CXL-SSD using
Filebench. \emph{Host WA} is the bytes written by the file system
(data and metadata) divided by the bytes of application data
reaching the device. Fileserver, Webproxy, and Webserver do not
sync writes; we exclude writes absorbed by the host page cache
(overwritten or deleted before writeback).
\emph{Device-internal WA} is the bytes written to NAND during the run
divided by the bytes of dirty cachelines in pages written back
by the device, capturing page-granular writeback amplification
rather than NAND FTL amplification.

\stitle{Host WA}
\sys's host WA is 1.0--1.9 and is at or below that of Ext4 and F2FS
on every workload. \sys's overhead comes from data, because writeback
from the host page cache copies whole dirty pages. Ext4 and F2FS write
back the same pages and additionally write block-granular metadata,
which raises their host WA to 11.6 and 9.6 on Webproxy. NOVA's host
WA is 1.1--1.9. It is within 0.1 of \sys's on every workload except
Webserver, where it is 1.5 and \sys's is 1.0.

\stitle{Device-internal WA}
\sys's device-internal WA is close to 1.0 on every workload.
Resident write buffering and packed metadata
logs allow updates to accumulate within pages before eviction,
reducing page-granular write amplification.
NOVA's pages, in contrast,
are often evicted while only part of each page has changed, yet the
device still writes the whole page to NAND.
ByteFS has a device-internal WA of up to 2.7.
It comes from its write log:
when the firmware applies the log to its final location in NAND,
it writes every page in full,
yet the logged updates cover only 6--9\% of
those pages on Fileserver, Varmail, and Webproxy.
ByteFS writes data pages in full, lowering overall WA to only 2.7.
Ext4 and F2FS have a device-internal WA of 1.0 because they
submit whole blocks. Their
amplification of small updates appears in host WA instead.

\subsection{\sys without \softcontrol}
\label{sec:fidi-ablation}

We measure how much \softcontrol contributes to
\sys's overall performance, using the five Filebench workloads on CMM-H.
We compare \sys with two variants without \softcontrol. Both variants
swap segments as \sys does but ignore the cache organization, essentially
treating the device cache as fully associative. The first variant prefetches the
incoming segment and evicts the outgoing segment using the
prefetch/evict commands. The second issues neither command, so the device's
replacement policy chooses the pages that leave the cache.

\begin{figure}[t]
\centering
\begin{tikzpicture}[x=1cm, y=0.0145cm, font=\scriptsize]
  \foreach \x/\a/\b/\l in {
      0.70/82.5/81.5/Fileserver, 1.95/47.7/56.6/Varmail,
      3.20/91.1/83.5/Webproxy, 4.45/94.0/99.0/OLTP,
      5.70/91.5/90.7/Webserver, 6.95/79.0/80.9/{Geo.\ mean}} {
    \draw[fill=dusabar] (\x-0.38, 0) rectangle (\x-0.02, \a);
    \draw[fill=dusabar!30] (\x+0.02, 0) rectangle (\x+0.38, \b);
    \node[rotate=90, anchor=east, inner sep=1.5pt] at (\x-0.20, \a) {\a};
    \node[rotate=90, anchor=east, inner sep=1.5pt] at (\x+0.20, \b) {\b};
    \node[anchor=north, inner sep=2pt] at (\x, 0) {\l};
  }
  \draw[densely dotted, thick] (0, 100) -- (7.7, 100);
  \node[anchor=south west, inner sep=1.5pt] at (0.05, 100)
    {\sys{}+\softcontrol{} performance};
  \draw[fill=dusabar] (3.75, 105) rectangle (3.97, 116);
  \node[anchor=west, inner sep=1.5pt] at (3.99, 110.5) {Prefetch+evict};
  \draw[fill=dusabar!30] (5.75, 105) rectangle (5.97, 116);
  \node[anchor=west, inner sep=1.5pt] at (5.99, 110.5) {No commands};
  \draw (0, 0) rectangle (7.7, 121);
  \foreach \y in {0, 25, 50, 75, 100}
    \draw (0, \y) -- (-0.06, \y) node[anchor=east, inner sep=1.5pt] {\y};
  \node[rotate=90, anchor=south, inner sep=0pt] at (-0.5, 60)
    {Throughput (\%)};
\end{tikzpicture}
\caption{Filebench throughput of \sys without \softcontrol on CMM-H as a percentage
of \sys's, when swaps use the prefetch and evict commands and when they use neither.}
\label{fig:fidi-ablation}
\end{figure}
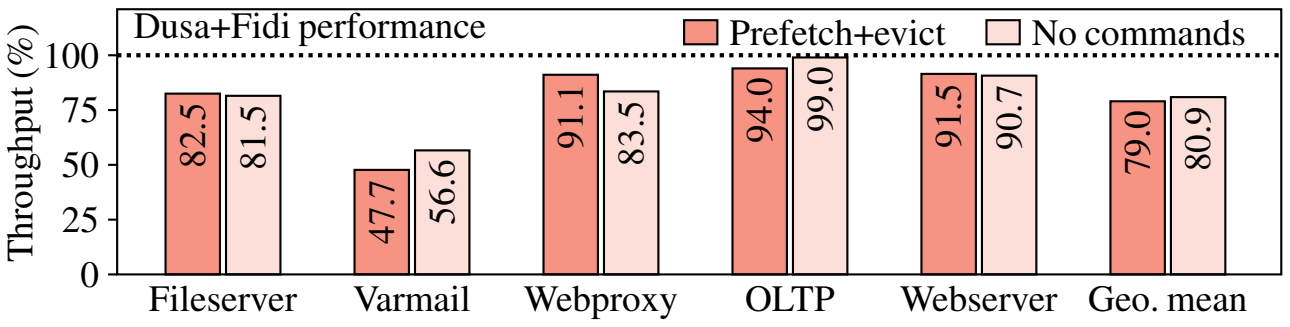

Without \softcontrol, throughput falls to 79.0\% of \sys's with the
prefetch and evict commands and to 80.9\% with neither in the geometric mean
(Figure~\ref{fig:fidi-ablation}).
Varmail loses the most, up to 52\%.
The loss comes from demand misses, because the wrong pages leave the
cache. The device evicts pages that \sys accessed earlier and still
needs, such as the directory and inode logs that a create or a delete
appends to, and the next access to such a page misses.
OLTP is barely affected: it keeps rewriting the same files, so the
pages it writes are always recently used, and the device's LRU policy
keeps them resident even without \softcontrol.

\sys without \softcontrol still outperforms the fastest baseline on
every workload, by 2.0$\times$ in the geometric mean with the commands
and 2.1$\times$ without them.
Both variants still allocate from segments that \sys has fetched, so a
write misses only when a cache conflict has displaced its page, whereas
the baselines place writes without regard to residency
(\sref{sec:cmmh-end-to-end}).

\subsection{\softcontrol Accuracy and Robustness}
\label{sec:inaccurate-fidi}

We evaluate how accurately \softcontrol tracks residency on CMM-H
and how \sys performs when the device changes residency on its own.

\stitle{Accuracy}
A microbenchmark checks whether \softcontrol's residency record matches
the device while \softcontrol keeps swapping pages. Forty foreground
threads each pin a page that \softcontrol records as resident in a
random set, access one cacheline of it, and unpin it. A background
thread repeatedly evicts a random resident page of a random set by
steering LRU (touching the other seven resident pages and loading a
non-resident one) and updates the record. Each swap should cost exactly
one NAND page read, and any other read is an unexpected miss. Across
five 60-second runs, with 3.1 billion foreground accesses and 331K--974K
swaps per run, no access misses unexpectedly.

\stitle{Impact of device-initiated changes}
\label{sec:device-changes}
A device may change residency on its own, for example by prefetching.
CMM-H fetches only the pages that the host requests, so we emulate such
changes on CMM-H with injector threads that load non-resident pages
without informing \softcontrol. In each round, an injector thread loads
a 2\,MB segment that \softcontrol records as non-resident, which brings
its pages into the cache and displaces resident pages of \sys, and then
sleeps. By varying the number of threads and the sleep time, we inject
21--670\,MB/s, 2--71\% of the 0.94\,GB/s at which CMM-H replaces
pages.

Up to 84\,MB/s (42 unrequested segments per second, 9\% of the device's bandwidth), \sys keeps 89--100\%
of its throughput on every workload except Varmail, which keeps
77--94\%. Varmail waits for the device on every operation, so each
displaced directory or inode log page that it later appends to costs a
miss.
Beyond 9\%, the injector also competes with \sys for the device's
bandwidth, and at 670\,MB/s Varmail keeps 32\% of its throughput and
Fileserver keeps 56\%.

\subsection{Sensitivity Study}
\label{sec:sensitivity-study}

In this section, we study how \sys's performance is affected by
device DRAM size, NAND bandwidth, and hardware control interfaces.
We run the first and the third study on CMM-H.
The DRAM cache of CMM-H has a fixed size, but \sys chooses which pages reside in it,
so we vary the DRAM size by limiting how much of the cache \sys uses.
We cannot change the NAND bandwidth of CMM-H,
so we vary NAND bandwidth on the CXL-SSD emulated with Cylon.

\stitle{Vary device DRAM cache size}
We run an FIO workload in which 40 threads each append to a private
file in 16\,KB writes, 48\,GB in total, and call \texttt{fsync} after
every write, and we measure its steady-state write bandwidth,
excluding the first and last 10\% of the bytes written.
We vary the amount of the cache that \sys uses from 16\,MB to 32\,GB.

From 64\,MB to 4\,GB, \sys sustains 0.92--0.94\,GB/s, the rate at
which CMM-H replaces pages (0.94\,GB/s). With a 16\,MB cache, throughput falls
to 0.63\,GB/s. The write buffer then holds too few 2\,MB segments to
keep a swap in progress while writers fill the other segments, so the
device idles between swaps and writers wait for free space. With 16 and
32\,GB, the buffer absorbs part of the 48\,GB writes before \sys must swap, so
bandwidth rises to 1.2 and 2.3\,GB/s; once the cache has filled,
\sys again swaps at the device's bulk replacement bandwidth (0.94\,GB/s).
\sys reaches that bandwidth with a 64\,MB cache,
0.13\% of CMM-H's DRAM cache. A larger buffer absorbs a
longer burst but does not raise sustained throughput.

\stitle{Vary SSD bandwidth}
\label{sec:ssd-bandwidth-sensitivity}
We scale the NAND bandwidth of the emulated CXL-SSD by $1\times$,
$2\times$, $4\times$, $8\times$, and $16\times$,
while keeping the device DRAM cache size fixed at 3.2\,GB.
At each setting, we first measure how fast the device can replace
pages, and then run an FIO workload on \sys in which 40 threads each append to
a private file in 16\,KB writes and call \texttt{fsync} after every
write.
The replacement rate rises from 0.94\,GB/s at $1\times$ to 14.0\,GB/s at
$16\times$. \sys's throughput rises from 0.82\,GB/s at $1\times$ to
12.7\,GB/s at $16\times$, staying at 86--91\% of the replacement rate
at every setting, so \sys keeps up as the NAND gets faster.

\stitle{Vary hardware control interfaces}
We measure \sys's segment swap bandwidth on CMM-H,
with the three configurations of \softcontrol in
\sref{sec:fidi}: both commands, prefetch only, and neither command.
With both commands, one background thread issues them, and
\sys swaps at the device's bulk replacement bandwidth (0.94\,GB/s). With prefetch
only, swap bandwidth peaks at 0.80\,GB/s with only one helper steering
the device's replacement policy.
Without either command, it is
0.29\,GB/s with one helper, 0.70\,GB/s with eight, and stays there with
sixteen.

\subsection{Recovery Overhead}
\label{sec:recovery-overhead}
We measure how long \sys takes to recover after a crash. We run the
YCSB-A workload over RocksDB (128M records) with 40 threads on CMM-H. While the
workload runs, we simulate a host crash by booting a new kernel with
kexec, without unmounting \sys; the device stays powered. Before
mounting \sys again, we evict every page in the device's
cache using the evict command, so that recovery reads all of its metadata from NAND.
Mount takes 6.5\,s in total. Prefetching the log segments takes 5.4\,s to
read 2.1M pages from NAND. The parallel log walk takes 0.16\,s,
and rebuilding the allocator takes 0.42\,s.

%% file: related.tex
\section{Related Work}
\label{sec:related}

\stitle{Software visibility into and control over hardware caches}
Placement techniques such as page coloring~\cite{page-coloring},
CacheDirector~\cite{cachedirector}, and Johnny
Cache~\cite{johnny-cache} reduce conflicts using knowledge of the
cache organization, but leave fetches and evictions to hardware.
Prefetching~\cite{mowry-prefetch,leap} controls admissions but not
evictions. Timing-based techniques recover cache organization and
replacement policies~\cite{maurice-llc,eviction-sets,abel-reineke,cachequery};
\softcontrol relies on these techniques (\sref{sec:fidi}).

Cache side-channel attacks evict lines by filling cache
sets~\cite{prime-probe,llc-prime-probe,cache-template} or steering
the replacement policy~\cite{reload-refresh}.
\softcontrol uses these primitives on devices without eviction
commands. Unlike attacks, which establish a known cache state
for individual measurements, \softcontrol maintains residency
information continuously. Kloda et al.~\cite{kloda-rtas19}
control an embedded CPU cache by invalidating a line and filling
the freed slot, analogous to \softcontrol's use of eviction
commands.

Gray-box systems infer operating-system file cache contents through
timing~\cite{graybox-sosp01} or by identifying and modeling the
replacement policy~\cite{dust-atc02}. Exact simulation requires
observing every input to the cache~\cite{graybox-sosp01}.
\softcontrol instead restricts client accesses to admitted pages,
allowing it to track and control cache contents without observing
every access.

StealthMem~\cite{stealthmem} is particularly close to \softcontrol.
It exploits the property that accesses to cached data do not
change residency, enforcing it by trapping accesses to other
pages mapping to protected sets. StealthMem protects a small,
fixed part of a CPU cache. In contrast, \softcontrol manages
the entire device cache, continuously replacing its contents
in bulk. It avoids traps through its access contract
(\sref{sec:fidi}) and tolerates unexpected device-initiated
evictions.

Hardware mechanisms also provide cache control through locking
and partitioning~\cite{colored-lockdown,catalyst} or specialized
device interfaces~\cite{flashtier,lightnvm,zns}.
\softcontrol requires no new hardware support.

\stitle{File systems for CXL-SSDs}
Strata~\cite{strata} manages a hierarchy of independently
addressable PM, SSD, and HDD tiers. In contrast, generic CXL-SSDs
expose DRAM and NAND through a single address space, requiring
\sys to manage residency within a firmware-controlled cache.

Several CXL-SSD file systems require specialized hardware support.
RomeFS~\cite{romefs} assumes a static partition into
\texttt{CXL.mem} and \texttt{CXL.io} zones.
ByteFS~\cite{bytefs} requires custom firmware that organizes
device DRAM as a cacheline-granular write log.
DJFS~\cite{djfs} targets a dual-interface CMM-H variant with
block-granular DMA over \texttt{CXL.io}.
These requirements prevent them from running on our unmodified
CMM-H device.

Transparent DAX~\cite{transparent-dax} runs on CMM-H, prefetching
a fixed-size region to absorb \texttt{fsync}-heavy appends.
It manages this region using S3-FIFO and writes evicted blocks
back through the file system. However, it does not account for
cache associativity and cannot detect unintended evictions;
its authors call for hardware support for pinning pages.
Habicht et al.~\cite{habicht-dimes24} track residency in page
tables and pin cached pages, assuming a software-managed
device cache. \softcontrol provides residency control on
hardware-managed caches without such support.

Persistent buffers in device memory are not new:
2B-SSD~\cite{2b-ssd} maps a capacitor-backed SSD buffer for
database logs, while ccNVMe~\cite{ccnvme} places NVMe submission
queues in persistent device memory.
Unlike these fixed, non-evictable regions, \sys's persistent
write buffer occupies a hardware-managed cache, requiring
software to manage its residency.

%% file: conclusion.tex
\section{Conclusion}

We presented \sys, a residency-driven file system for CXL-SSDs.
\sys uses
device DRAM as a persistent write buffer,
directing writes to free space in resident segments.
It replenishes
this space by swapping segments between DRAM and NAND in bulk.
\softcontrol enables software
to control cache residency on unmodified devices.
On Samsung's CMM-H, \sys
achieves low write latency and high sustained write throughput, outperforming
state-of-the-art file systems by 2.6$\times$
in the geometric mean across five Filebench workloads.